\documentclass[conference]{IEEEtran}

\usepackage{cite}
\usepackage{amsmath,amssymb}
\usepackage{url}
\usepackage{graphicx}
\usepackage{todonotes}
\usepackage{xcolor}

\graphicspath{{figures/}{code/}}

\begin{document}

\title{XOR-SAT and Belief Propagation for Correlation Surfaces in Fault-Tolerant Quantum Circuits}

% Double-blind: restore the real author block for the camera-ready version.
\author{
    \IEEEauthorblockN{Alexandru Paler}
    \IEEEauthorblockA{\textit{Department of Computer Science}\\
        \textit{Aalto University}, Espoo, Finland}
    \and
    \IEEEauthorblockN{Ioana Moflic}
    \IEEEauthorblockA{\textit{Department of Computer Science}\\
        \textit{Aalto University}, Espoo, Finland}
}

\maketitle

\begin{abstract}
Fault-tolerant quantum computations built from surface-code lattice surgery are commonly specified as ZX-diagrams, whose logical correctness is certified by \emph{correlation surfaces}: sets of stabilizers that propagate logical Pauli operators from inputs to outputs. Computing these surfaces relies either on general SAT encodings or ad-hoc graph traversal. We show that correlation surfaces are solutions of an XOR-SAT instance, derived from a ZX-diagram by decomposing every spider into three-legged spiders with linear parity (``pairwise'') or equality (``all-or-none'') constraints. This formulation (i) is solvable in polynomial time by Gaussian elimination, (ii) detects local and non-local applications of the Hopf rule through unsatisfiability, and (iii) maps directly to a parity-check matrix, so that message-passing decoders such as belief-propagation (BP) and ordered statistics decoding (OSD) can be reused as correlation-surface compilers. Moreover, the SAT formulation can be used by MaxSAT solvers for compiling optimal (i.e. minimal size) correlation surfaces. We show that BP-OSD finds every existing surface and is more than two orders of magnitude faster than MaxSAT on large diagrams. Its surfaces are on average only 2--8\% larger than the minimum, while the surfaces found by a SAT solver can be more than 1000 times larger. We run benchmarks on ZX diagrams with up to $10^5$ spiders, and show that our method makes just-in-time compilation of large fault-tolerant circuits practical.
\end{abstract}


\section{Introduction}

Large-scale quantum computers will execute programs fault-tolerantly: every logical qubit is encoded in a quantum error-correcting (QEC) code, such as the surface code~\cite{fowler2012surface}, and logical gates are realized by sequences of code deformations (lattice surgery~\cite{horsman2012surface} or braiding) laid out in space-time. Compiling a quantum program produces a three-dimensional space-time layout, often millions of elementary blocks large~\cite{Gidney2021RSA}, that has to be checked before being executed. The certificates of correctness for such a layout are its \emph{correlation surfaces}~\cite{paler2018specification}.

A correlation surface identifies the set of stabilizer measurements whose combined outcome relates a logical Pauli operator at the inputs to a logical Pauli operator at the outputs. Correlation surfaces define which logical operator a layout implements, determine the Pauli-frame corrections that have to be tracked during execution, and specify the logical observables that the real-time decoder has to report. An incorrectly computed surface silently yields a wrong computation. For design automation, the computation of correlation surfaces plays the role that equivalence checking~\cite{burgholzerQCECJKQTool2021} and constraint propagation play in classical logic synthesis: it has to be exact, it has to scale to very large designs, and, for just-in-time compilation, it has to be fast enough to run alongside the hardware.

Correlation surfaces were introduced for fault-tolerant computation with the topological cluster state~\cite{raussendorf2007topological, raussendorf2007fault, fowler2009topological}, and were later also constructed for lattice surgery on the Raussendorf lattice~\cite{herr2018lattice}. Methods for constructing correlation surfaces of braided surface codes have been proposed in~\cite{paler2014mapping, paler2016synthesis}. A method for finding correlation surfaces using a mapping to Boolean satisfiability was first described in~\cite{paler2014design} for braided surface codes and in~\cite{tan2024sat} for lattice-surgery surface codes. 

Recent interest in the compilation of surface code computations has led to compilers such as~\cite{watkins2024high} (based on Pauli-based computation~\cite{litinski2019game}) and~\cite{suau2026tqec} (based on the ZX-calculus). Other lattice-surgery compilers route the operations as edge-disjoint paths~\cite{Beverland2022EDP}, optimize layouts by topological program transformations~\cite{Zhou2026TopoLS}, or use pipe diagrams beyond the surface code, e.g.\ for the color code~\cite{Herzog2026Pipe}. The latter compiler also includes a polynomial algorithm for computing correlation surfaces. An efficient correlation surface search for lattice surgery has been presented in~\cite{hao2026efficient}, and computing correlation surfaces in polynomial time was identified as a necessary step of an algorithm-scale compilation pipeline in~\cite{hao2026compilation}. Surface-code compilation has also been formulated as a mapping and routing problem~\cite{molavi2025dependency}, and MaxSAT has been used to solve qubit mapping and routing optimally~\cite{molavi2022qubit}.

The connection between braided surface codes and the ZX-calculus was identified by~\cite{hanks2020effective} and for lattice surgery by~\cite{de2020zx}. A more general mapping between braided surface codes and string diagrams is given in~\cite{kupper2025string}, and the connection between surgery, braiding, ZX and correlation surfaces is sketched in~\cite{paler2025untangling}. ZX-based circuit optimizers, such as PyZX~\cite{Kissinger2020, Duncan2020} and Pandora~\cite{Moflic2025}, rewrite very large ZX-diagrams, and correlation surfaces have to be computed on diagrams of the same size. In the ZX-calculus, correlation surfaces are a special case of Pauli webs~\cite{bombin2024unifying}, which build on the correspondence between phase-free ZX-diagrams and CSS codes~\cite{kissinger2022phase} and are used to construct and verify fault-tolerant protocols~\cite{townsend2023floquetifying, rodatz2024floquetifying, rodatz2025fault}. At the level of circuits, the same objects appear as detecting regions and stabilizer flows, which are computed automatically by Stim~\cite{gidney2021stim} and used to design new error-correction circuits~\cite{mcewen2023relaxing}, and as the outcome and spacetime codes of Clifford circuits~\cite{delfosse2023spacetime}.

\emph{Contribution}. Herein, we move away from the general SAT encodings of~\cite{paler2014design, tan2024sat} and, based on the ZX formalism, show how to compute correlation surfaces in polynomial time.

To the best of our knowledge, this is the first work that computes correlation surfaces of minimum size, using MaxSAT, that uses the decoders BP and BP-OSD to compute correlation surfaces, and that compares SAT, MaxSAT, BP and BP-OSD on the same instances in terms of solve time, success rate and surface size. Our contributions are:
\begin{enumerate}
    \item a local encoding of correlation surfaces of arbitrary ZX-diagrams as a XOR-SAT instance;
    \item an extension of the encoding to a MaxSAT instance, with one soft clause per wire of the ZX-diagram, which computes correlation surfaces of minimum size;
    \item a method to detect non-local properties of ZX-diagrams, such as applications of the Hopf rule between sub-diagrams, as unsatisfiability of the encoding;
    \item a reformulation of the encoding as a parity-check matrix, which enables belief propagation (BP) and BP-OSD, as used for decoding QEC codes, to compute correlation surfaces;
    \item a numerical evaluation of the scalability of the approach on diagrams with up to $10^5$ spiders;
    \item a comparison of SAT, MaxSAT, BP and BP-OSD on the same instances, in terms of solve time, success rate, and size of the computed surfaces relative to the minimum.
\end{enumerate}

\section{Methods}

Computing correlation surfaces is also an optimization problem, but where constraints are over GF(2). Thus, finding the smallest surface is similar to decoding a classical linear code: find the vector of lowest weight that satisfies a set of parity checks for a given syndrome. This problem is NP-hard~\cite{berlekamp1978inherent}, but decoders such as BP-OSD~\cite{fossorier1995soft, roffe2020decoding, panteleev2021degenerate} solve it approximately and fast. The same link between quantum compilation and decoding was found by Amy and Mosca, who showed that minimizing the number of T gates of a circuit is a decoding problem for punctured Reed-Muller codes~\cite{amy2019tcount}. Decoded Quantum Interferometry uses the same link in a quantum algorithm, by turning optimization problems such as max-XORSAT into decoding problems~\cite{jordan2025optimization}. In the other direction, MaxSAT has been used as an exact decoder for quantum color codes~\cite{berent2024decoding}. We apply this idea to correlation surfaces: SAT and MaxSAT give exact answers, and decoders give fast approximate ones.

\subsection{Correlation surfaces as XOR constraints}

\begin{figure}[t]
\centering
\includegraphics[width=\linewidth]{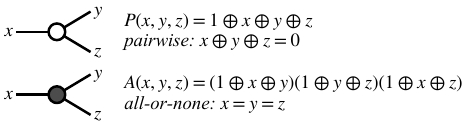}
\caption{Constraints of a three-spider for Z-type correlation surfaces. A Z-spider (white) admits any even subset of its legs (pairwise construction, $P$); an X-spider (dark) admits all or none of its legs ($A$). For X-type surfaces the roles of the two spider types are swapped.}
\label{fig:spiders}
\end{figure}

The maximum arity (number of legs) of a spider in a surface-code pipe diagram is four, and we call a spider with $n$ legs an $n$-spider (e.g.\ four-spider). Depending on the type of the spider, there are two ways in which correlation surfaces can be constructed (Fig.~\ref{fig:spiders}): a) pairwise, where any two legs of the spider are connected to each other; b) all or none of the legs together.

Whenever correlations are built pairwise, in the case of the four-spider, it is possible to have two simultaneous disjoint correlation surfaces spanned. However, it is challenging to express this construction in a linear manner through Boolean expressions. Therefore, we decompose each four-spider into two three-spiders connected through an auxiliary leg, which is a valid ZX rewrite (spider unfusion). For each three-spider we assume that there are three legs called $x$, $y$ and $z$.

The expression for the pairwise construction at the three-spider is:
\begin{align}
P(x,y,z) = (1 \oplus x \oplus y \oplus z)
\end{align}

Having decomposed all spiders into three-spiders, the all-or-none expression is:
\begin{align}
A(x,y,z) = (1 \oplus x \oplus y)(1 \oplus y \oplus z)(1 \oplus x \oplus z)
\end{align}
Note that $A$ is equivalent to $x = y = z$; one of its three factors is redundant, so that it contributes two independent linear equations.

Any of the legs of a spider can be I/O, and spiders can be connected to each other through their legs. The correlation surface construction is then expressed as a conjunction of the pairwise and all-or-none expressions for each of the three-spiders. The resulting expression is an XOR-SAT formula, which can be solved using Gaussian elimination.

\begin{figure}[t]
\centering
\includegraphics[width=0.4\linewidth]{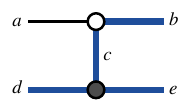}
\caption{Example~1: ZX-diagram of a lattice-surgery CNOT (control on top, target at the bottom). The highlighted edges form the Z-type correlation surface for a $Z$ operator on the target input ($d=1$, $a=0$), i.e.\ $Z_d \mapsto Z_b Z_e$.}
\label{fig:cnot}
\end{figure}

\begin{figure*}[t]
\centering
% (a)-(c): dac_cnot_sat.pdf, (d)-(e): fig_small.pdf; same height, together about \textwidth
\includegraphics[height=1.5in]{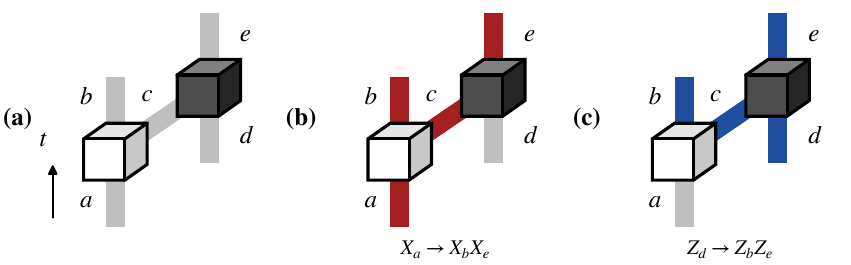}\hfill
\includegraphics[height=1.5in]{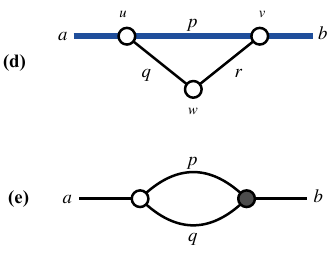}
\caption{(a)--(c) Example~2: correlation surfaces of the CNOT on a pipe diagram. (a) Schematic pipe diagram of the CNOT of Fig.~\ref{fig:cnot}: cubes are spiders (white: Z-spider of the control, dark: X-spider of the target), pipes are edges, open pipes are I/O legs, and time runs upwards. The ancilla patch of the actual lattice surgery is fused into the pipe $c$. (b) X-type surface (red) for $a=1$, $d=0$: $X_a \mapsto X_b X_e$. (c) Z-type surface (blue) for $d=1$, $a=0$: $Z_d \mapsto Z_b Z_e$. A pipe belongs to a surface exactly when its variable is $1$. (d) Example~4: two Z-type surfaces for the input $a$, $\{a,p,b\}$ (highlighted, minimum size) and $\{a,q,r,b\}$. (e) Example~5: the Hopf rule; no Z-type surface contains $a$.}
\label{fig:pipe}
\label{fig:small}
\end{figure*}

\emph{Example 1 (ZX-diagram of a CNOT).} A lattice-surgery CNOT, implemented through an ancilla patch with a $Z\!Z$ merge followed by an $X\!X$ merge, reduces after spider fusion to the ZX-diagram in Fig.~\ref{fig:cnot}~\cite{de2020zx}: a Z-spider on the control wire (legs $a$, $b$) and an X-spider on the target wire (legs $d$, $e$), joined by the edge $c$. For Z-type surfaces, the Z-spider gives the pairwise term $P(a,b,c)$, which is the single equation $a \oplus b \oplus c = 0$. The X-spider gives the all-or-none term $A(c,d,e)$, which is the two equations $c \oplus d = 0$ and $d \oplus e = 0$. The whole CNOT is therefore described by three linear equations over five variables.

\emph{Example 2 (correlation surfaces on a pipe diagram).} In a pipe diagram, every cube is a spider, every pipe between two cubes is an edge, and every open pipe is an I/O leg~\cite{de2020zx, suau2026tqec}. The kind of a cube fixes the type of its spider, and with it whether the cube gives a $P$ or an $A$ term. A variable is $1$ when the correlation surface runs through the pipe. Fig.~\ref{fig:pipe}(a) shows the CNOT of Example~1 in this form. The control and target patches are time-like pipes, and the pipe $c$ is the lattice surgery between them.

A surface is built by fixing the I/O pipes and following the terms of the cubes. For an X-type surface, the roles of the spiders are swapped: the white cube gives the all-or-none term $A(a,b,c)$, and the dark cube gives the pairwise term $P(c,d,e)$. Setting $a=1$ forces $b=c=1$ at the white cube. The dark cube then needs $d \oplus e = 1$, and with $d=0$ we get $e=1$. The surface runs through the pipes $a$, $b$, $c$ and $e$ (Fig.~\ref{fig:pipe}(b)), so $X$ on the control input becomes $X \otimes X$ on both outputs. The Z-type surface of Fig.~\ref{fig:pipe}(c) is built the same way and is derived in Example~3. A layout with millions of cubes gives millions of such short equations, each with at most four variables.

\subsection{Correlation surfaces with XOR-SAT}

We give the XOR-SAT formula to a SAT solver in conjunctive normal form. An equation over $k \le 4$ variables becomes the clauses that forbid its assignments of the wrong parity. A query asks whether a surface contains a given I/O leg. The formula is built once, and each query only adds an assumption. If the formula is satisfiable, the legs with value $1$ in the model form a correlation surface. If it is unsatisfiable, no surface contains that leg.

Whenever we are interested in determining if a correlation surface can span a given set of I/O legs, we set the corresponding variables to 1 and let the solver compute the values of the other variables. For example, if $x$ is I/O, and we want to compute the correlation surface starting from it, we can set, depending on the type of the spider, either $P(x=1,y,z)$ or $A(x=1,y,z)$ and let the solver determine the values of $y$ and $z$.

\emph{Example 3 (a surface by XOR-SAT).} For the CNOT of Example~1, $P(a,b,c)$ gives four clauses that forbid the four odd assignments, e.g.\ $(\neg a \vee b \vee c)$ forbids $a=1, b=c=0$. $A(c,d,e)$ gives the three clauses $(\neg c \vee d)$, $(\neg d \vee e)$ and $(\neg e \vee c)$. Fixing the target input $d=1$ forces $c=e=1$ through $A$, and then $a \oplus b = 1$ through $P$. Fixing additionally the control input $a=0$ yields $b=1$, so that the surface (highlighted in Fig.~\ref{fig:cnot} and Fig.~\ref{fig:pipe}(c)) connects $Z$ on the target input to $Z \otimes Z$ on the outputs, which is the expected action of a CNOT. Fixing instead $a=1$ and $d=0$ forces $c=e=0$ and $b=1$, i.e.\ $Z_c \mapsto Z_c$.

A SAT solver returns some surface, but not necessarily the smallest one. A query has many solutions, because a closed surface, which touches no I/O leg, can be added to any surface. A MaxSAT solver that minimizes the number of variables set to $1$ returns a surface of minimum size.

\emph{Example 4 (a surface that is not minimal).} In Fig.~\ref{fig:small}(d), the Z-spiders $u$ and $v$ are connected directly by the edge $p$, and through the Z-spider $w$ by the edges $q$ and $r$. The equations are $a \oplus p \oplus q = 0$, $q \oplus r = 0$ and $b \oplus p \oplus r = 0$. For $a=1$, both $\{a,p,b\}$ and $\{a,q,r,b\}$ are surfaces. They differ by the closed surface $\{p,q,r\}$. A SAT solver may return either of them, while MaxSAT returns $\{a,p,b\}$, with three edges instead of four.

\emph{Hopf rule.} The Hopf rule of the ZX-calculus states that a Z-spider and an X-spider connected by two edges can be disconnected~\cite{coecke2011interacting}. Our encoding detects this through unsatisfiability.

\emph{Example 5 (Hopf rule).} In Fig.~\ref{fig:small}(e), the Z-spider $u$ has the I/O leg $a$, the X-spider $v$ has the I/O leg $b$, and the two spiders share the edges $p$ and $q$. The Z-spider gives $a \oplus p \oplus q = 0$, and the X-spider gives $p = q = b$. Together, they force $a = 0$. Setting $a=1$ therefore makes the formula unsatisfiable: no Z-type surface leaves the diagram through $a$. This agrees with the diagram after the Hopf rule, where $a$ ends in a single-legged Z-spider. Setting $b=1$ is satisfiable, with $p=q=1$ and $a=0$.

In general, an I/O leg that is forced to $0$ points to such a structure. Moreover, when restricting some of the I/O variables, we can detect non-local Hopf rule applications between ZX diagram regions which behave like spiders of opposite types connected by two legs.

% \todo[inline]{Unfinished: define precisely what a non-local Hopf application is and how it is detected (e.g.\ from the unsatisfiable core).}

\subsection{Correlation surfaces with BP and BP-OSD}

\begin{figure}[t]
\centering
\includegraphics[width=\linewidth]{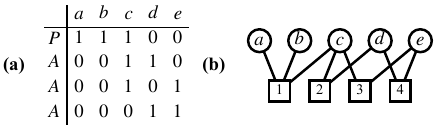}
\caption{Example~6: the CNOT of Example~1 as a decoding problem. (a) Parity-check matrix $H$; one of the three $A$ rows is redundant. Correlation surfaces are the vectors $v$ with $Hv = 0$, here $v = (a,b,c,d,e) = (0,1,1,1,1)$. (b) Tanner graph of $H$ used by BP.}
\label{fig:pcm}
\end{figure}

We can use belief propagation (BP) instead of Gaussian elimination or XOR-SAT for constructing correlation surfaces. This approach is similar to how one would decode (quantum) error-correcting codes.

We translate the XOR-SAT expression into a \emph{parity-check matrix} (PCM), which is then transformed into a Tanner graph (Fig.~\ref{fig:pcm}(b)) where: 1) the variables are the columns of the matrix (representing the legs of the spiders from the ZX diagram), 2) the checks are the rows of the matrix, 3) the edges are the non-zero entries in the PCM.

A query for the I/O leg $e$ moves the column of $e$ to the right-hand side. Let $H'$ be the matrix without this column and $s$ the column itself. We look for a vector $v$ with $H'v = s$, where $s$ is the syndrome and $v$ is the error. A surface of minimum size is a solution of minimum weight, so finding it is minimum-weight syndrome decoding, which is NP-hard~\cite{berlekamp1978inherent}. %MaxSAT solves this problem exactly, and decoders solve it approximately, but much faster.

\emph{Example 6 (CNOT as a decoding problem).} For the query $d=1$ of Example~3, the syndrome is the column of $d$ in Fig.~\ref{fig:pcm}(a), $s = (0,1,0,1)$. A decoder returns $(a,b,c,e) = (0,1,1,1)$, which is the surface found by the SAT solver.

BP exchanges messages along the edges of the Tanner graph. Every variable starts with the same small probability of being in the surface, which favours small surfaces. BP stops when its hard decision $v$ satisfies $H'v = s$. On our instances BP often does not converge. A query has many solutions of similar size (Example~4), and BP cannot choose between them. Quantum codes show the same effect, where it is caused by degenerate errors~\cite{panteleev2021degenerate, roffe2020decoding}.

Ordered statistics decoding (OSD) solves this problem~\cite{fossorier1995soft, panteleev2021degenerate}. OSD sorts the columns of $H'$ by the BP output and solves $H'v = s$ by Gaussian elimination on the most reliable columns. It therefore always returns a solution if one exists, and the BP output steers it towards a small one. If the returned $v$ does not satisfy $H'v = s$, no surface contains the queried leg. BP-OSD thus answers every query correctly, while the size of the surface is only close to the minimum. OSD of higher order searches more solutions and finds smaller surfaces, at a higher cost.

\section{Results}

% Table generated by code/make_table.py from code/benchmark_data.json
% Generated by code/make_table.py from code/benchmark_data.json -- do not edit by hand.
\begin{table*}[t]
\centering
\caption{Benchmark results per number of spiders $n$. Surfaces exist: queries with a surface (SAT is exact). Size / min: average ratio to the minimum size computed by MaxSAT, on the queries where MaxSAT finished. MaxSAT times and sizes only include the queries that finished within the time limit.}
\label{tab:results}
\footnotesize
\setlength{\tabcolsep}{2pt}
\begin{tabular*}{\textwidth}{@{\extracolsep{\fill}}rrr|rrrr|rrr|rrr|rr@{}}
\hline
 & & Surfaces & \multicolumn{4}{c|}{Time per query (ms)} & \multicolumn{3}{c|}{Found (\% of existing)} & \multicolumn{3}{c|}{Size (edges)} & \multicolumn{2}{c}{Size / min} \\
$n$ & Queries & exist (\%) & BP & BP-OSD & SAT & MaxSAT & BP & BP-OSD & MaxSAT & SAT & BP-OSD & MaxSAT & BP-OSD & SAT \\
\hline
$10^{2}$ & 240 & 75 & 0.13 & 0.18 & 0.10 & 2.4 & 48 & 100 & 100 & 68 & 40 & 39 & 1.04 & 3.8 \\
$10^{3}$ & 400 & 68 & 1.0 & 1.5 & 0.67 & 68 & 46 & 100 & 100 & 266 & 68 & 61 & 1.07 & 18 \\
$5\cdot 10^{3}$ & 400 & 63 & 5.6 & 8.9 & 7.9 & 1\,313 & 47 & 100 & 99 & 979 & 133 & 102 & 1.08 & 57 \\
$10^{4}$ & 400 & 56 & 11 & 21 & 31 & 2\,398 & 58 & 100 & 99 & 1\,802 & 112 & 71 & 1.06 & 155 \\
$5\cdot 10^{4}$ & 400 & 61 & 62 & 126 & 719 & 44\,442 & 56 & 100 & 93 & 13\,284 & 184 & 64 & 1.06 & 1\,269 \\
$10^{5}$ & 400 & 64 & 127 & 304 & 1\,985 & 112\,137 & 58 & 100 & 47 & 17\,445 & 267 & 33 & 1.02 & 1\,794 \\
$5\cdot 10^{5}$ & 100 & 80 & 561 & 726 & 4\,870 & -- & 58 & 100 & 0 & 22\,566 & 428 & -- & -- & -- \\
\hline
\end{tabular*}
\end{table*}

\begin{figure}[t]
\centering
\includegraphics[width=\linewidth]{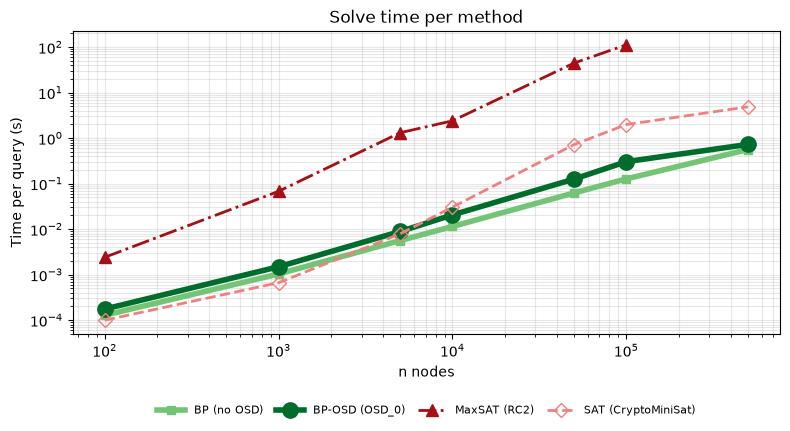}
\caption{Average solve time per query as a function of the number of spiders $n$, averaged over all configurations with the same $n$. Only the solver calls are timed. For MaxSAT, only the queries that finished within the time limit are included; at $n = 5\cdot 10^5$ no MaxSAT query finished.}
\label{fig:time}
\end{figure}

\begin{figure}[t]
\centering
\includegraphics[width=\linewidth]{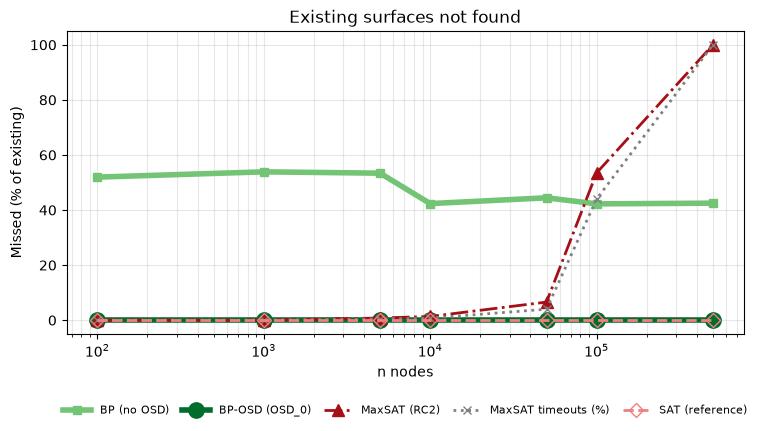}
\caption{Surfaces that exist but are not found, in percent of the existing surfaces. SAT is exact and serves as the reference. BP-OSD finds every existing surface. MaxSAT misses surfaces only when it reaches its time limit (grey line, in percent of all queries). Plain BP misses about half of the surfaces.}
\label{fig:missed}
\end{figure}

\begin{figure}[t]
\centering
\includegraphics[width=\linewidth]{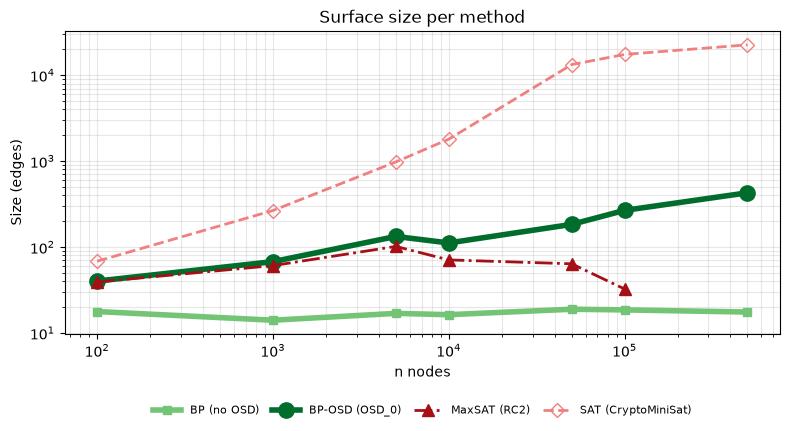}
\caption{Average size (number of edges) of the surfaces found by each method. MaxSAT gives the minimum size. Its average drops for large $n$ because only the easier queries finish within the time limit. Plain BP is averaged only over the queries where it converged, which have small surfaces.}
\label{fig:sizes}
\end{figure}

We generate random ZX-diagrams with $n$ spiders, from $10^2$ to $5\cdot 10^5$, with $1.2n$ or $1.6n$ edges, and with $1\%$ or $10\%$ of the spiders carrying an I/O leg. We use random diagrams on purpose. Benchmarks from real algorithms would need large-scale ZX-diagrams from which the state injections have been removed, and such diagrams would not show how the methods scale and perform as the size, the density and the number of I/O legs change. For each of these configurations we draw $10$ random spider colourings, and for each colouring we query $10$ randomly chosen I/O legs, which gives $100$ queries per configuration. All methods answer the same queries. We time only the solver calls; building the formula, the matrix and the decoder is not included.

We use CryptoMiniSat~\cite{soos2009extending} as the SAT-solver, because it exploits the XOR-SAT structure of our formulas. It recovers the XOR constraints from the clauses and solves them by Gaussian elimination, next to the usual clause learning. A general SAT solver sees only the clauses, and long chains of XOR constraints can be hard to solve by clause reasoning alone. MaxSAT uses the RC2 solver with Glucose~4 and a time limit of $180$\,s per query.

BP and BP-OSD use the ldpc package~\cite{roffe2020decoding}. Both run min-sum BP with a parallel schedule, a scaling factor of $1.0$, the same prior error rate of $0.01$ for every edge, and at most $50$ iterations. BP-OSD then applies OSD of order $0$ (OSD-0): a single Gaussian elimination on the columns ordered by the BP output. A new decoder is built for every query, and this time is not included. The simulations ran on a server with two 96-core AMD EPYC~9684X processors and 1.5\,TB of memory.

Table~\ref{tab:results} lists all measured metrics per $n$; the figures show the main trends.

\emph{Solve time.} Fig.~\ref{fig:time} shows that SAT is the fastest method for small diagrams, but its time grows faster than that of the decoders. From about $10^4$ spiders on, BP and BP-OSD are faster than SAT. At $n = 10^5$, BP-OSD needs $0.3$\,s per query and SAT $2$\,s; at $n = 5\cdot 10^5$, BP-OSD needs $0.7$\,s and SAT $4.9$\,s. MaxSAT is $10$ to $370$ times slower than BP-OSD, and the gap grows with $n$. It needs more than $100$\,s per query at $n=10^5$.

The solve times reported in~\cite{tan2024sat}, which are seconds to minutes for the synthesis of subroutines, cannot be compared with the solve times reported here, because the correlation surfaces of all stabilizers are solved together with the positions and orientations of the pipes. In contrast, herein, we focus exclusively on the correlation surface and ignore the layout.

\emph{Found surfaces.} Fig.~\ref{fig:missed} shows that BP-OSD finds every existing surface, as expected from the Gaussian elimination in OSD, and never reports a surface where none exists. MaxSAT is also exact, but reaches its time limit on a growing number of queries: it misses at most $7\%$ of the surfaces up to $n = 5\cdot 10^4$, about half at $n=10^5$, and all of them at $n = 5\cdot 10^5$. Plain BP misses between $42\%$ and $54\%$ of the existing surfaces, because it does not converge when a query has many solutions (Example~4).

\emph{Surface size.} Fig.~\ref{fig:sizes} shows the main difference between the exact methods. SAT returns surfaces that grow quickly with $n$, to more than $10^4$ edges on average. The surfaces of BP-OSD stay close to the minimum: on the queries where MaxSAT finished, they are only $2\%$ to $8\%$ larger than the minimum, while the SAT surfaces are $4$ to $1800$ times larger. When plain BP converges, it finds a surface of minimum size, but this happens only for about half of the queries. BP-OSD thus combines the two properties that matter: it is exact like SAT, and its surfaces are almost as small as those of MaxSAT, at a fraction of the cost.

\section{Conclusion}

We showed that the correlation surfaces of a ZX-diagram, and thus of a lattice-surgery pipe diagram, are the solutions of a system of short XOR constraints. The same encoding can be solved by SAT, by MaxSAT for surfaces of minimum size, and by BP-OSD after turning each query into a decoding problem. Unsatisfiable queries reveal Hopf rule applications. In our benchmarks, BP-OSD found every existing surface, ran more than two orders of magnitude faster than MaxSAT on large diagrams, and returned surfaces close to the minimum size, while SAT surfaces were up to three orders of magnitude larger. Computing small correlation surfaces is thus a decoding problem, and the decoders built for quantum error correction solve it well.

\section*{Acknowledgement}
This research was sponsored by the State of Maryland through the QSANDRA program at the University of Maryland’s Applied Research Laboratory for Intelligence and Security (ARLIS). We acknowledge the financial support of the Finnish Ministry of Education and Culture through the Quantum Doctoral Education Pilot Program (QDOC VN/3137/2024-OKM-4) and the Research Council of Finland through the Finnish Quantum Flagship project (Aalto 358877).

\clearpage

\bibliographystyle{IEEEtran}
\bibliography{__main}

\end{document}